\documentclass[aps,prd,reprint,nofootinbib,superscriptaddress,floatfix]{revtex4-2}

\usepackage{amsmath,amssymb,bm}
\usepackage{graphicx}
\usepackage{booktabs}
\usepackage[colorlinks=true,citecolor=blue,linkcolor=blue,urlcolor=blue]{hyperref}
\usepackage{xcolor}

\newcommand{\Jt}{\mathcal{I}_{\theta}}
\newcommand{\vL}{v_{\mathrm L}}
\hypersetup{
  pdftitle={Tilted near-circular charged-particle orbits around a weakly magnetized Schwarzschild black hole},
  pdfauthor={A. M. Al Zahrani},
  pdfsubject={Relativistic charged-particle dynamics in a magnetized Schwarzschild spacetime},
  pdfkeywords={black holes, charged particles, magnetic fields, inclined orbits, quasi-invariants, chaos}
}

\begin{document}

\title{Tilted near-circular charged-particle orbits around a weakly magnetized Schwarzschild black hole}

\author{A. M. Al Zahrani}
\affiliation{Physics Department, King Fahd University of Petroleum \& Minerals, Dhahran 31261, Saudi Arabia}
\date{\today}

\begin{abstract}
We study charged-particle orbits that are tilted with respect to the magnetic equatorial plane around a Schwarzschild black hole immersed in a weak, asymptotically uniform magnetic field. The initial data are specified by the orbit's guiding radius, tilt angle, and signed magnetic coupling. We choose a simultaneous radial and polar turning point and impose instantaneous radial force balance. These conditions determine the canonical azimuthal angular momentum and the conserved energy. We show that exact non-equatorial constant-radius timelike orbits do not exist when the magnetic coupling is nonzero. The constructed orbits must therefore breathe radially. We introduce a polar quasi-invariant and derive its exact evolution equation. In the weak-coupling regime, we obtain Jacobi-elliptic and driven-oscillator approximations for the polar and radial motions, as well as a relativistic correction to the leading Larmor precession rate. We test these results using long numerical integrations, both magnetic orientations, a parameter scan, and convergence tests. At stronger coupling, Poincar\'e sections and variational equations reveal interleaved regular and chaotic windows. The sampled quasi-invariant distinguishes coherent resonant motion from broadband behavior, although its variation alone is not a criterion for chaos. The analytical and numerical frequencies agree at the percent level, and the magnetic interaction shifts the geodesic three-to-two polar--radial crossing. We finally discuss possible applications to tilted accretion flows and quasiperiodic oscillations, together with the limitations of the test-particle model.
\end{abstract}

\maketitle

\section{Introduction}

Astrophysical black holes are not isolated objects. They interact with the surrounding matter through accretion disks, coronae, and jets. The plasma in these systems carries electric currents and generates magnetic fields that extend into the vicinity of the event horizon. Several observational estimates of magnetic-field strengths have been reported for stellar-mass and supermassive black-hole systems~\cite{Daly2019,Piotrovich2011,Silantev2013,Piotrovich2015}. More recently, horizon-scale polarimetric observations of M87* have provided direct information about the ordered magnetic field in the emitting region~\cite{EHTVII2021,EHTVIII2021}. The study of magnetized black holes is therefore astrophysically well motivated.

Magnetic fields play an important role in accretion, particle acceleration, and jet formation. In the Blandford--Znajek mechanism, magnetic flux threading a rotating black hole enables its rotational energy to be extracted electromagnetically and carried outward as Poynting flux~\cite{BlandfordZnajek1977}. For the magnetic-field strengths inferred around astrophysical black holes, the electromagnetic stress-energy can give negligible corrections to the spacetime geometry~\cite{AlZahrani2022}. The Lorentz force on a particle can nevertheless be important because it is proportional to the particle's charge-to-mass ratio. This motivates the test-field approximation. A standard analytic example is the asymptotically uniform magnetic field obtained in Ref.~\cite{Wald1974}.

Two smallness assumptions must be distinguished. A weak \emph{test field} means that its stress-energy does not appreciably distort the Schwarzschild geometry. The dimensionless Lorentz coupling $b$, defined below, also depends on the particle's charge-to-mass ratio and need not be small merely because the field is a test field~\cite{FrolovShoom2010}. The perturbative part of this paper concerns the additional regime $|b|\ll1$; the exact equations, initial-data construction, and nonexistence result do not require that expansion.

Charged-particle motion around weakly magnetized black holes has been intensively studied. Early investigations established the main properties of circular motion and stability in Schwarzschild and Kerr backgrounds~\cite{GaltsovPetukhov1978,AlievGaltsov1989,AlievOzdemir2002}. Equatorial motion near a weakly magnetized Schwarzschild black hole was analyzed in detail in Ref.~\cite{FrolovShoom2010}. The effects of weak electric charge and magnetic fields on circular orbits and the innermost stable circular orbit were studied further in Refs.~\cite{AlZahrani2021,AlZahrani2022}. Three-dimensional motion, escape, and chaotic capture--escape dynamics were considered in Refs.~\cite{AZFS2013,AlZahrani2014}; nonlinear time-series diagnostics have also been applied directly to charged motion in the same magnetized Schwarzschild system~\cite{Panis2019}. Radial and latitudinal oscillations about equatorial circular orbits, together with their possible relation to quasiperiodic oscillations (QPOs), were investigated in Refs.~\cite{Kolos2015,Tursunov2016,Kolos2017,Qi2023}. The spin of the test body and the resulting off-equatorial dynamics have also been considered recently~\cite{Oteev2025,Shahzadi2026}.

The closest related studies are Refs.~\cite{Panis2019,Kenzhebayeva2024,Shahzadi2026}. Reference~\cite{Panis2019} considered the fate and chaos of an ionized Keplerian disk initially inclined to the uniform magnetic field. The ionization initial data used there do not impose the simultaneous radial--polar turning point and instantaneous radial force balance used in the present work. Reference~\cite{Kenzhebayeva2024} showed that stable off-equatorial circular extrema do not occur for a pure uniform field, in contrast to the combined uniform and split-monopole field considered there. We extend this result within the pure uniform-field model. Our no-go theorem excludes fixed-latitude equilibria, whether stable or unstable, as well as constant-radius timelike trajectories with an oscillating latitude. Reference~\cite{Shahzadi2026} includes the nonspinning charged limit in a study of off-equatorial nonintegrability and chaos in the same background. We do not claim that chaos itself is new. The new results are the force-balanced inclined family, the exact drift law of the polar quasi-invariant, the constant-radius no-go theorem, and the analytical breathing and precession formulas.

In the relativistic thin-disk approximation, the dominant orbital motion outside the plunging region is approximately circular, with a much slower inward drift~\cite{AbramowiczFragile2013}. Circular geodesics therefore provide the zeroth-order orbital description of a thin accretion disk. The angular momentum of an accretion flow, however, does not have to be aligned with the symmetry axis of the black hole. Observational motivation includes the precessing disk--jet system in SS~433~\cite{Fabrika2004} and the warped maser disk in NGC~4258~\cite{Herrnstein2005}. Numerical simulations show that a tilted flow can remain misaligned and undergo global precession~\cite{Fragile2007}. The precession of an extended inner flow has also been proposed as a source of low-frequency QPOs~\cite{Ingram2009}. These considerations motivated the study of tilted circular geodesics around a Kerr black hole in Ref.~\cite{AlZahrani2024}. The inclined near-circular trajectories considered here may similarly provide local kinematic models for elements of a tilted magnetized flow, although a real disk is a fluid system and cannot be represented as a collection of independent test particles.

Kerr geodesic motion remains integrable because a hidden symmetry gives rise to the Carter constant~\cite{Carter1968}. This constant separates the radial and polar motions. In particular, tilted circular orbits can be parametrized by their radius and Carter constant, or equivalently by their radius and inclination angle~\cite{AlZahrani2024}. No analogous exact separation constant is known for generic charged-particle motion in a Schwarzschild spacetime with an external uniform magnetic field.

In this paper, we study inclined near-circular motion in this magnetized system. The problem differs from the usual epicyclic analysis, which treats infinitesimal latitudinal perturbations of an equatorial circular orbit. We choose the initial event to be both a lower polar turning point and a radial turning point and impose instantaneous radial force balance there. This gives closed expressions for the canonical azimuthal angular momentum and the conserved energy. The subsequent trajectory is not exactly circular: for every $b\ne0$, its radius undergoes a small breathing motion while the particle oscillates across the equatorial plane.

We introduce a polar quantity $\mathcal I_\theta$ whose exact derivative is proportional to the radial velocity. It is not an additional constant of motion. However, it remains nearly constant when the radial breathing is small, and we refer to it as a polar quasi-invariant. We use it to derive approximate expressions for the polar oscillation and radial breathing. We also derive the Larmor precession rate of the orbital plane. The analytical results are tested using long integrations, both signs of the magnetic coupling, and a scan over the guiding radius and coupling magnitude. We then study $\mathcal I_\theta$ in regular and chaotic regimes. A changing quasi-invariant does not imply chaos, and a large variation can occur in a regular resonant orbit. We therefore classify the motion independently using Poincar\'e sections and the variational equations. The values of $\mathcal I_\theta$ sampled at the same polar phase are then used to compare coherent and broadband behavior.

We also compare the radial and polar frequencies with the ratios discussed in QPO models~\cite{RemillardMcClintock2006,KluzniakAbramowicz2002,Strohmayer2001,AbramowiczKluzniak2001}. The Schwarzschild geodesic ratio already crosses $3:2$. We calculate how the magnetic coupling shifts this crossing for an inclined breathing orbit. These single-particle frequencies provide dynamical timescales, but they should not be interpreted as a complete disk QPO model.

The paper is organized as follows. Section~\ref{sec:eom} reviews the dimensionless equations of motion derived in Ref.~\cite{AZFS2013}. Section~\ref{sec:quasi} introduces the polar quasi-invariant. Section~\ref{sec:tilted} constructs the inclined near-circular initial data. Section~\ref{sec:nogo} proves the absence of exact non-equatorial constant-radius timelike orbits for $b\ne0$. Numerical examples and a family scan are presented in Sec.~\ref{sec:numerics}, followed by the quasi-invariant/chaos connection in Sec.~\ref{sec:chaos}. Section~\ref{sec:oscillations} gives the perturbative oscillation formulae and compares them with directly measured frequencies. Section~\ref{sec:precession} studies the Larmor precession, Sec.~\ref{sec:qpo} discusses the possible relation to disk variability and QPOs, and Sec.~\ref{sec:summary} summarizes the results. We use geometrized units in which
\begin{equation}
 G=c=k_{\mathrm e}=1,
 \qquad
 k_{\mathrm e}=\frac{1}{4\pi\epsilon_0},
 \label{eq:units}
\end{equation}
unless conventional units are restored explicitly.

\section{Equations of motion}\label{sec:eom}

We consider a Schwarzschild black hole of mass $M$ and gravitational radius $r_g=2M$. In standard Schwarzschild coordinates,
\begin{equation}
\begin{aligned}
 ds^2={}&-f\,dt^2+f^{-1}dr^2
 +r^2\left(d\theta^2+\sin^2\theta\,d\phi^2\right),\\
 f={}&1-\frac{r_g}{r}.
\end{aligned}
\end{equation}
The asymptotically uniform test magnetic field is described by the Wald potential~\cite{Wald1974},
\begin{equation}
 A_\phi=\frac{B_\infty}{2}r^2\sin^2\theta,
 \qquad A_t=A_r=A_\theta=0,
\end{equation}
where $B_\infty$ is the magnetic-field strength measured at infinity.

Let $m$ and $q$ be the particle rest mass and charge, respectively, let $\tau$ denote its proper time, and let $u^\mu=dx^\mu/d\tau$ be its four-velocity. The Lorentz-force equation is
\begin{equation}
 \frac{D u^\mu}{d\tau}=\frac{q}{m}F^\mu{}_{\nu}u^\nu .
\end{equation}
Stationarity and axial symmetry give the conserved specific energy and canonical azimuthal angular momentum
\begin{equation}
 E=-\left(u_t+\frac{q}{m}A_t\right)=-u_t,
 \qquad
 L_z=u_\phi+\frac{q}{m}A_\phi .
 \label{eq:EL_def}
\end{equation}
Following Ref.~\cite{AZFS2013}, we introduce
\begin{equation}
\begin{aligned}
 T&=\frac{t}{r_g}, &
 \rho&=\frac{r}{r_g}, &
 \sigma&=\frac{\tau}{r_g},\\
 \ell&=\frac{L_z}{r_g}, &
 b&=\frac{qB_\infty r_g}{2m}.
\end{aligned}
\label{eq:dimensionless}
\end{equation}
In SI units the same coupling can be written in terms of the signed cyclotron frequency as
\begin{equation}
 b=\frac{qB_\infty}{m}\frac{GM}{c^3}.
 \label{eq:b_SI}
\end{equation}
For example, $|b|=0.01$ around a $10M_\odot$ black hole corresponds to $B_\infty\simeq1.15\times10^{-5}\ {\rm G}$ for an electron and $B_\infty\simeq2.12\times10^{-2}\ {\rm G}$ for a proton. A value of $q/m$ must therefore be specified before $B_\infty$ can be found from $b$. For a fixed black-hole mass, Eq.~\eqref{eq:b_SI} shows that $b$ determines the product $(q/m)B_\infty$. The same $b$ is obtained if $|B_\infty|$ is increased while $|q|/m$ is decreased by the same factor. The sign of $b$ is the sign of $qB_\infty$ relative to the chosen azimuthal orientation. We use $b$ as the signed Lorentz-coupling parameter throughout the paper. It should not be interpreted as a magnetic-field measurement by itself.

The equations describe an individual charged particle. They can also be applied formally to a weakly charged macroscopic tracer with a specified net $q/m$. A neutral fluid element cannot, however, be replaced by an effective charged particle, and collective magnetohydrodynamic forces cannot in general be described using a single $q/m$. We also neglect radiation reaction, collisions, and synchrotron losses. The timescales calculated below are relevant only when these dissipative timescales are longer than the orbital timescale of interest.

A prime denotes differentiation with respect to $\sigma$; in particular, $T'=dT/d\sigma$. The two first integrals are
\begin{equation}
 T'=\frac{E}{1-1/\rho},
 \qquad
 \phi'=\frac{\ell}{\rho^2\sin^2\theta}-b .
 \label{eq:phidot}
\end{equation}
In these variables, the equations of motion derived in Ref.~\cite{AZFS2013} take the form
\begin{align}
 \rho''={}&\frac{1}{2}(2\rho-3)
 \left[\theta'^2+\frac{\ell^2}{\rho^4\sin^2\theta}\right]\notag\\
 &+\frac{2b\ell-1}{2\rho^2}
 -\frac{b^2}{2}(2\rho-1)\sin^2\theta,
 \label{eq:rhoeq}\\
 \theta''={}&-\frac{2}{\rho}\rho'\theta'
 +\frac{\ell^2\cos\theta}{\rho^4\sin^3\theta}
 -b^2\sin\theta\cos\theta .
 \label{eq:thetaeq}
\end{align}
The four-velocity normalization $u^\mu u_\mu=-1$ gives
\begin{equation}
\begin{aligned}
E^2={}&\rho'^2+\left(1-\frac1\rho\right)
\Bigg[1+\rho^2\theta'^2
+\frac{\ell^2}{\rho^2\sin^2\theta}\\
&\hspace{3.2cm}-2b\ell+b^2\rho^2\sin^2\theta\Bigg].
\end{aligned}
\label{eq:energy_full}
\end{equation}
The equations are invariant under reflection across the equatorial plane. They are also invariant under
\begin{equation}
 (\phi,\ell,b)\longrightarrow(-\phi,-\ell,-b).
 \label{eq:orientation_symmetry}
\end{equation}
This transformation changes the azimuthal direction of a solution. Without loss of generality, we use the branch that approaches positive $\ell$ when $b\to0$. The branch with the opposite azimuthal direction follows from Eq.~\eqref{eq:orientation_symmetry} by changing the signs of both $\ell$ and $b$. We still consider both signs of $b$ on the positive-$\ell$ branch because they represent the two relative orientations of the Lorentz force and orbital angular momentum.

\section{A polar quasi-invariant}\label{sec:quasi}

The quantity that organizes the polar motion is
\begin{equation}
 \Jt=\rho^4\theta'^2+\frac{\ell^2}{\sin^2\theta}+b^2\rho^4\sin^2\theta .
 \label{eq:Itheta_def}
\end{equation}
Using this definition, the normalization condition can be rearranged exactly as
\begin{equation}
\begin{aligned}
 E^2&=\rho'^2+V(\rho;\Jt),\\
 V(\rho;\Jt)&=\left(1-\frac1\rho\right)
 \left(1-2b\ell+\frac{\Jt}{\rho^2}\right).
\end{aligned}
\label{eq:radial_V}
\end{equation}
Equation~\eqref{eq:radial_V} is an algebraic rewriting of the normalization condition. We do not hold $\Jt$ fixed when integrating the full equations. Differentiating Eq.~\eqref{eq:Itheta_def} and using Eq.~\eqref{eq:thetaeq}, we obtain
\begin{equation}
 \Jt'=4b^2\rho^3\rho'\sin^2\theta .
 \label{eq:Itheta_drift}
\end{equation}
For a constant radius, Eq.~\eqref{eq:Itheta_drift} gives $\Jt'=0$. In the full problem, the radial breathing drives the variation of $\Jt$, with an additional factor of $b^2$. We do not assume that the radial frequency is much smaller than the polar frequency. We instead test the quasi-invariant approximation directly by requiring the radial excursion and the fractional change of $\Jt$ to remain small. A conservative cycle-by-cycle estimate is given in Sec.~\ref{sec:oscillations}.

The perturbative orders follow directly from Eq.~\eqref{eq:Itheta_drift}. The radial--polar coupling in $\Jt'$ starts at order $b^2$. For the force-balanced family constructed below, the leading radial forcing gives $\delta\rho=O(b^2)$ and $\rho'=O(b^2)$ away from resonance. It follows that $\Jt'=O(b^4)$, although the constants and frequencies can have corrections of order $b$. The coupling that breaks the geodesic angular-momentum separation therefore first appears dynamically at second order.

In the geodesic limit $b=0$, Eq.~\eqref{eq:Itheta_def} reduces to $L^2/r_g^2$, where $L$ is the conserved total angular momentum. Since $L_z=L\cos i$ and $\ell=L_z/r_g$,
\begin{equation}
 \Jt=\ell^2\sec^2 i,
 \qquad
 r_g^2(\Jt-\ell^2)=L^2-L_z^2.
 \label{eq:schw_carter}
\end{equation}
For Schwarzschild geodesics the quantity $Q=L^2-L_z^2$ is the Carter constant associated with the polar motion. Equation~\eqref{eq:schw_carter} therefore shows explicitly how $\Jt-\ell^2$ reduces to $Q/r_g^2$ when the magnetic coupling vanishes.

The quantity $\Jt$ is useful for nearly fixed-radius motion, but it is not a general measure of integrability. This can be seen from the flat-space uniform-field limit. Our dimensionless variables are scaled by $r_g$, so the limit $M\to0$ at fixed physical $r$, $B_\infty$, $q/m$, and $L_z$ gives $\rho\to\infty$, $b\to0$, and $\ell\to\infty$. It cannot be obtained by simply setting $M=0$ in the dimensionless equations. We instead define, in geometrized units,
\begin{equation}
 \beta\equiv\frac{qB_\infty}{2m}=\frac{b}{r_g},
 \qquad
 \widehat{\mathcal I}_\theta\equiv r_g^2\Jt .
 \label{eq:physical_quasi_def}
\end{equation}
Restoring $r$, $\tau$, and $L_z$ gives
\begin{align}
 \widehat{\mathcal I}_\theta
 &=
 r^4\left(\frac{d\theta}{d\tau}\right)^2
 {}+\frac{L_z^2}{\sin^2\theta}
 {}+\beta^2r^4\sin^2\theta ,
 \label{eq:physical_quasi}\\
 \frac{d\widehat{\mathcal I}_\theta}{d\tau}
 &=
 4\beta^2r^3\frac{dr}{d\tau}\sin^2\theta .
 \label{eq:physical_quasi_drift}
\end{align}
The scale $r_g$ does not appear in Eq.~\eqref{eq:physical_quasi_drift}. Hence $\widehat{\mathcal I}_\theta$ can vary even for regular motion in a uniform magnetic field in Minkowski spacetime. This problem is integrable in cylindrical coordinates. The momentum along the field is conserved, and the transverse motion is described by the cyclotron guiding center. A regular helical trajectory can nevertheless have a changing spherical radius and a changing $\widehat{\mathcal I}_\theta$. The condition $\Jt'\ne0$ is therefore not, by itself, evidence for chaos.

\section{Tilted near-circular orbits}\label{sec:tilted}

We now construct tilted near-circular initial data in a form parallel to the tilted circular Kerr construction. The polar motion oscillates about the equatorial plane between
\begin{equation}
 \theta_- = \frac{\pi}{2}-i,
 \qquad
 \theta_+ = \frac{\pi}{2}+i,
\end{equation}
where $i$ is the tilt angle. We choose the initial event $\sigma=0$ to be the lower polar turning point and define
\begin{equation}
 \theta_0\equiv\theta(0)=\frac{\pi}{2}-i,
 \qquad
 \theta'(0)=0,
 \qquad
 \sin\theta_0=\cos i .
 \label{eq:theta0_def}
\end{equation}
We take $0\leq i<\pi/2$. The limit $i=0$ is the equatorial circular family, whereas $i\to\pi/2$ reaches the coordinate axis and is excluded from the regular non-axial construction. The stable near-circular applications below use $\rho_0>3$, outside the Schwarzschild ISCO in the geodesic limit; more generally, the perturbative family also requires $\kappa^2>0$.

Evaluating the exact definition~\eqref{eq:Itheta_def} at this event gives
\begin{equation}
 \mathcal I_{\theta,0}
 =\ell^2\sec^2 i+b^2\rho_0^4\cos^2 i .
 \label{eq:tilt_relation}
\end{equation}
No frozen-radius approximation is used in Eq.~\eqref{eq:tilt_relation}; it is the exact initial value of the quasi-invariant at $\rho(0)=\rho_0$ and $\theta'(0)=0$. It should not be interpreted as a time-independent identity along the subsequent breathing orbit.

An exact circular orbit would require $\rho'=\rho''=0$ for all time. Section~\ref{sec:nogo} shows that this is impossible for a non-equatorial orbit in the present system. A polar turning point by itself implies only $\theta'(0)=0$; it does not imply $\rho'(0)=0$. We select the relative phase of the two oscillations by choosing the same initial event to be a radial turning point and impose instantaneous radial force balance there:
\begin{equation}
\begin{aligned}
 \rho(0)&=\rho_0, & \rho'(0)&=0, & \rho''(0)&=0,\\
 \theta(0)&=\frac{\pi}{2}-i, & \theta'(0)&=0.
\end{aligned}
\label{eq:initial_conditions}
\end{equation}
These are exact initial conditions defining the particular near-circular family studied below. The condition $\rho''(0)=0$ is instantaneous force balance and does not imply that the radius remains constant afterward.
Substitution into Eq.~\eqref{eq:rhoeq} gives
\begin{equation}
\begin{aligned}
0={}&(\rho_0-2b\ell\rho_0)\cos i
+b^2\rho_0^3(2\rho_0-1)\cos^3 i\\
&+\frac{\ell^2(3-2\rho_0)\sec i}{\rho_0}.
\end{aligned}
\label{eq:radial_balance}
\end{equation}
Solving for the canonical angular momentum yields
\begin{equation}
\begin{aligned}
\ell_\pm={}&-\frac{b\rho_0^2\cos^2 i}{2\rho_0-3}\\
&\pm\frac{\rho_0\cos i}{2\rho_0-3}
\sqrt{2\rho_0-3
+4b^2\rho_0^2(\rho_0-1)^2\cos^2 i}.
\end{aligned}
\label{eq:Lpm}
\end{equation}
We use $\ell=\ell_+$ throughout. This branch approaches positive azimuthal angular momentum in the Schwarzschild limit $b\to0$. The branch with the opposite azimuthal direction is obtained by applying Eq.~\eqref{eq:orientation_symmetry}, so treating it separately would duplicate the same radial and polar dynamics.

Substituting the initial conditions~\eqref{eq:initial_conditions} into the exact normalization equation~\eqref{eq:energy_full} gives the conserved energy
\begin{equation}
E^2=
\frac{(\rho_0-1)
\left[(1-2b\ell)\rho_0^2+b^2\rho_0^4\cos^2 i+\ell^2\sec^2 i\right]}
{\rho_0^3} .
\label{eq:E2_tilt}
\end{equation}
Equations~\eqref{eq:Lpm} and \eqref{eq:E2_tilt} are the central analytic construction. Equation~\eqref{eq:E2_tilt} is exact within the test-field model for the specified initial conditions; it is not an expansion in $b$, $i$, or the radial amplitude. The equations determine the initial data from $(\rho_0,i,b)$, but the subsequent orbit is near-circular rather than exactly circular.

\begin{figure*}[t]
\includegraphics[width=\textwidth]{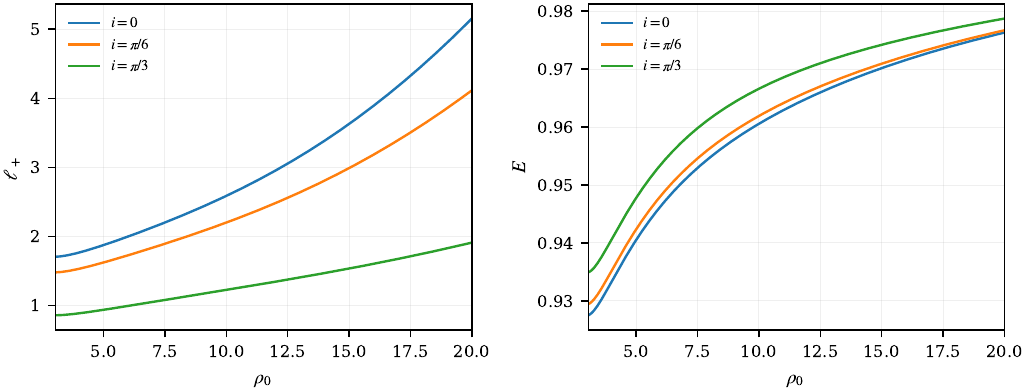}
\caption{Canonical azimuthal angular momentum (left) and energy (right) as functions of the guiding radius for $b=0.01$ and three inclination angles.}
\label{fig:constants}
\end{figure*}

Figure~\ref{fig:constants} shows $\ell_+$ and $E$ as functions of the guiding radius. The geodesic limit is recovered smoothly:
\begin{equation}
 \ell_+\to \frac{\rho_0\cos i}{\sqrt{2\rho_0-3}},
 \qquad
 E^2\to \frac{2(\rho_0-1)^2}{\rho_0(2\rho_0-3)} .
\end{equation}

\section{Absence of exact non-equatorial constant-radius timelike orbits for \texorpdfstring{$b\ne0$}{nonzero coupling}}\label{sec:nogo}

The construction above should not be confused with an exact family of non-equatorial constant-radius orbits. Inside the Schwarzschild horizon the radial coordinate is timelike, and a timelike particle cannot remain at constant radius. At the horizon, the constant-radius generators are null. It therefore remains to examine whether such timelike orbits can exist in the exterior region.

First suppose that both $\rho=\rho_0$ and $\theta=\theta_0$ are constant. Equation~\eqref{eq:thetaeq} gives, for regular non-axial motion,
\begin{equation}
 \cos\theta_0\left(
 \frac{\ell^2}{\rho_0^4\sin^4\theta_0}-b^2
 \right)=0 .
\end{equation}
The off-equatorial branch therefore requires
\begin{equation}
 \ell=\pm b\rho_0^2\sin^2\theta_0 .
 \label{eq:fixed_latitude_branch}
\end{equation}
Substituting Eq.~\eqref{eq:fixed_latitude_branch} into the radial equation gives
\begin{equation}
 0=
 \begin{cases}
 -1/(2\rho_0^2), & \ell=+b\rho_0^2\sin^2\theta_0,\\[2mm]
 -2b^2\sin^2\theta_0-1/(2\rho_0^2),
 & \ell=-b\rho_0^2\sin^2\theta_0,
 \end{cases}
\end{equation}
Both right-hand sides are negative for every finite $\rho_0>0$. Neither branch can satisfy radial force balance. Hence no fixed-latitude off-equatorial orbit exists.

A second possibility would be a constant radius with an oscillating polar angle. If $\rho=\rho_0$ is constant, Eq.~\eqref{eq:Itheta_drift} makes $\Jt$ constant. Eliminating $\theta'^2$ from Eq.~\eqref{eq:rhoeq} by means of Eq.~\eqref{eq:Itheta_def} yields
\begin{equation}
 0=\frac{(2\rho_0-3)\Jt}{2\rho_0^4}
 +\frac{2b\ell-1}{2\rho_0^2}
 -2b^2(\rho_0-1)\sin^2\theta .
 \label{eq:constant_radius_contradiction}
\end{equation}
For $b\ne0$ and $\rho_0\ne1$, the last term changes with $\theta$, while the other terms are constant. Equation~\eqref{eq:constant_radius_contradiction} cannot then hold during a polar oscillation. The remaining value, $\rho_0=1$, is the horizon and does not describe a timelike orbit. We conclude that no non-equatorial timelike constant-radius orbit exists for a nonzero magnetic coupling. This conclusion does not apply when $b=0$. In that limit spherical symmetry is restored, and the usual inclined Schwarzschild circular geodesics reappear.

The inclined trajectories constructed here must therefore breathe radially. This breathing is a property of the exact equations of motion and not a numerical artifact.

\section{Numerical tilted near-circular motion}\label{sec:numerics}

The representative and frequency-validation trajectories are integrated with an adaptive eighth-order Dormand--Prince method (DOP853), relative tolerance $10^{-10}$, absolute tolerance $10^{-12}$, and maximum step $\Delta\sigma=1$. The family scan uses relative tolerance $2\times10^{-8}$, absolute tolerance $2\times10^{-10}$, and maximum step $0.75$. For the representative trajectory extended to $\sigma=20000$, the maximum relative violation of the normalization constraint~\eqref{eq:energy_full} is $5.5\times10^{-14}$.

\begin{figure*}[!t]
\centering
\includegraphics[width=0.48\textwidth]{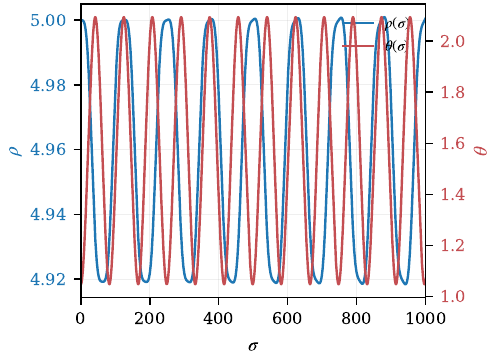}
\caption{Time series for the tilted near-circular orbit with $b=0.01$, $i=\pi/6$, and $\rho_0=5$. The radius executes a small breathing motion, while the polar angle oscillates across the equatorial plane.}
\label{fig:timeseries}
\end{figure*}

As a representative example, take
\begin{equation}
 b=0.01,
 \qquad
 i=\frac{\pi}{6},
 \qquad
 \rho_0=5 .
\end{equation}
The positive branch of Eq.~\eqref{eq:Lpm} gives
\begin{align}
 \ell&=1.62382, & E&=0.942349,\notag\\
 \mathcal{I}_{\theta,0}&=3.56258.&&
\end{align}
We integrate Eqs.~\eqref{eq:rhoeq} and \eqref{eq:thetaeq} using the initial data of Eq.~\eqref{eq:initial_conditions}. Figure~\ref{fig:timeseries} displays the first $1000$ units of dimensionless proper time. Over the longer interval $0\leq\sigma\leq5000$, the orbit remains bounded in
\begin{equation}
 4.9129\leq\rho\leq5.0073 .
\end{equation}

\begin{figure*}[!t]
\includegraphics[width=\textwidth]{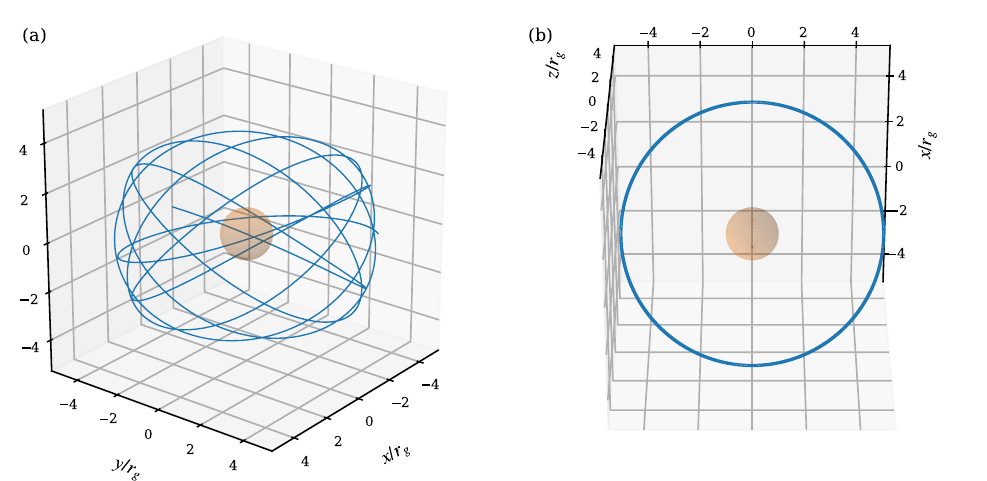}
\caption{The representative orbit over $0\leq\sigma\leq600$ in (a) the inertial azimuthal coordinate and (b) the co-precessing coordinate $\bar\phi=\phi+\vL\sigma$, using $\vL=0.009427$. Panel (b) is viewed approximately along the mean orbital-plane normal so that the closed inclined orbit is visible. The sphere marks the horizon $\rho=1$.}
\label{fig:3d}
\end{figure*}

The three-dimensional orbit is shown in Fig.~\ref{fig:3d}. In the inertial azimuthal coordinate, the orbital plane precesses. After the transformation $\bar\phi=\phi+\vL\sigma$, the trajectory becomes approximately closed in the co-precessing frame. The relativistic Larmor lag rate $\vL$ is derived in Sec.~\ref{sec:precession}; the signed nodal rate in the inertial frame is $-\vL$.

\begin{figure*}[t]
\begin{minipage}[t]{0.48\textwidth}
\centering
\textbf{(a)}\\[-1mm]
\includegraphics[width=\linewidth]{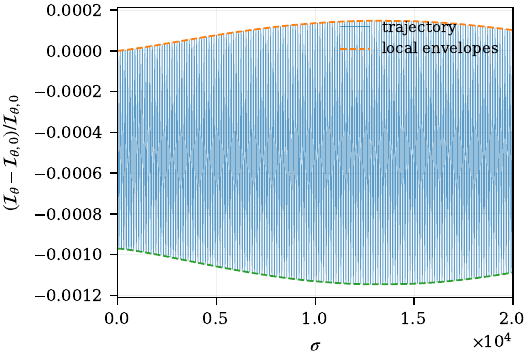}
\end{minipage}
\hfill
\begin{minipage}[t]{0.48\textwidth}
\centering
\textbf{(b)}\\[-1mm]
\includegraphics[width=\linewidth]{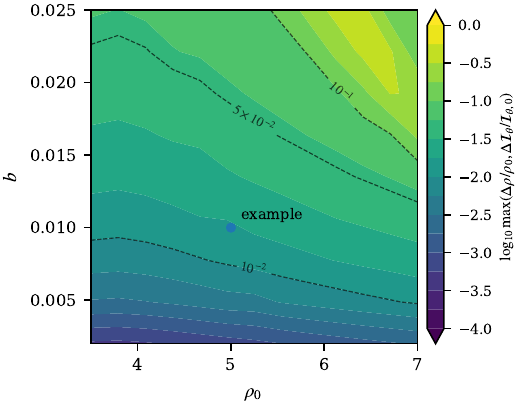}
\end{minipage}
\caption{Numerical diagnostics. (a) Fractional variation of the polar quasi-invariant over $0\leq\sigma\leq20000$ for the representative orbit; the dashed local envelopes turn over, showing slow modulation rather than monotonic secular growth. (b) Family scan for $i=\pi/6$ and the positive-$b$ orientation. Each of the $117$ trajectories is evolved through $\sigma=1000$; the color scale shows $\log_{10}\max(\Delta\rho/\rho_0,\Delta\mathcal I_\theta/\mathcal I_{\theta,0})$, and the marker denotes the representative orbit.}
\label{fig:numerical_diagnostics}
\end{figure*}

Figure~\ref{fig:numerical_diagnostics}(a) shows the fractional variation of the polar quasi-invariant over $0\leq\sigma\leq20000$. Its envelope appears to grow during the first several thousand units, but the longer integration shows a turnover followed by a decrease. The behavior is a slow modulation rather than a monotonic drift. The maximum absolute variation is $1.15\times10^{-3}$, so $\Jt$ remains a good quasi-invariant for the representative weak-field orbit. The normalization error is much smaller, which confirms that the modulation is dynamical and not an accumulation of numerical error.

Table~\ref{tab:validation} gives five additional tests. All six cases are evolved through $\sigma=20000$. They include both signs of $b$, a larger inclination, and stronger-coupling cases. In general, increasing the coupling magnitude or the inclination increases the radial breathing and the variation of $\Jt$. All six trajectories remain bounded, and the maximum normalization error is below $2.8\times10^{-12}$.

\begin{table*}[!t]
\caption{Numerical validation. The table reports the integration endpoint and positive branch $\ell_+$. The last two columns are $\delta_\rho^{\max}\equiv\max|\rho-\rho_0|/\rho_0$ and $\delta_{\mathcal I}^{\max}\equiv\max|\mathcal I_\theta-\mathcal I_{\theta,0}|/\mathcal I_{\theta,0}$.}
\label{tab:validation}
\begin{ruledtabular}
\begin{tabular}{ccccccc}
$\rho_0$ & $b$ & $i$ & $\sigma_{\max}$ & $\ell_+$ & $\delta_\rho^{\max}$ & $\delta_{\mathcal I}^{\max}$ \\
\hline
$4$ & $0.01$ & $\pi/6$ & $20000$ & $1.53187$ & $1.22\times10^{-2}$ & $3.45\times10^{-4}$ \\
$5$ & $0.01$ & $\pi/6$ & $20000$ & $1.62382$ & $1.87\times10^{-2}$ & $1.15\times10^{-3}$ \\
$5$ & $-0.01$ & $\pi/6$ & $20000$ & $1.67739$ & $1.71\times10^{-2}$ & $9.80\times10^{-4}$ \\
$5$ & $0.02$ & $\pi/6$ & $20000$ & $1.63825$ & $5.65\times10^{-2}$ & $1.24\times10^{-2}$ \\
$5$ & $0.03$ & $\pi/6$ & $20000$ & $1.67800$ & $1.05\times10^{-1}$ & $4.47\times10^{-2}$ \\
$5$ & $0.01$ & $\pi/4$ & $20000$ & $1.32606$ & $3.66\times10^{-2}$ & $1.92\times10^{-3}$ \\
\end{tabular}
\end{ruledtabular}
\end{table*}

Figure~\ref{fig:numerical_diagnostics}(b) gives a systematic numerical scan rather than a perturbative validity estimate. The positive-$b$ grid contains $13$ uniformly spaced radii, $3.5\leq\rho_0\leq7.0$ with $\Delta\rho_0=7/24$, and $9$ uniformly spaced couplings, $0.002\leq b\leq0.025$ with $\Delta b=0.002875$, for $13\times9=117$ trajectories. Each is evolved from $\sigma=0$ to $\sigma=1000$, with $i=\pi/6$. The plotted quantity is the larger of the fractional radial excursion and the fractional quasi-invariant variation during that interval. The scan confirms an extended weak-coupling region of bounded near-circular motion and shows the gradual loss of accuracy as $b$ increases.

\section{Quasi-invariant behavior in regular and chaotic regimes}\label{sec:chaos}

\subsection{Dynamical setting and scope}

We first separate three parts of the analysis. The drift law of $\Jt$ is exact, its resonance interpretation is perturbative, and the classification of an orbit as regular or chaotic is numerical. After fixing $E$ and $\ell$, the meridional state
\begin{equation}
 \bm X=(\rho,\rho',\theta,\theta')
 \label{eq:meridional_state}
\end{equation}
defines an autonomous system with two degrees of freedom. The normalization condition restricts the motion to a three-dimensional energy surface. In the geodesic limit, $\Jt=L^2/r_g^2$ supplies the additional integral, and a generic bound orbit is confined to an invariant torus in the reduced phase space.

For $b\ne0$, $\Jt$ changes as the radius breathes. This does not establish chaos. A regular periodic or quasiperiodic orbit can have a large but coherent modulation of $\Jt$. The flat-space example following Eq.~\eqref{eq:physical_quasi_drift} also shows that $\widehat{\mathcal I}_\theta$ can vary in an integrable system. We therefore do not use $\Jt'\ne0$ or the range of $\Jt$ to identify chaos. We first classify the orbit using phase-space geometry and sensitivity to initial conditions. We then examine the quasi-invariant sampled at a fixed polar phase.

\subsection{Resonant modulation of the exact drift}

The exact drift law shows how the radial and polar motions exchange an energy-like quantity. For a nearly harmonic tilted orbit,
\begin{equation}
 \cos\theta\simeq\sin i\cos(\omega_\theta\sigma),
 \label{eq:polar_harmonic_chaos}
\end{equation}
equatorial-reflection symmetry gives
\begin{equation}
 \sin^2\theta\simeq
 1-\frac{\sin^2i}{2}
 \left[1+\cos(2\omega_\theta\sigma)\right].
 \label{eq:polar_squared_harmonic}
\end{equation}
The factor $2$ appears because $\sin^2\theta$ has the same value above and below the equatorial plane and therefore repeats twice in one polar cycle. Writing $\rho=\rho_0+\delta\rho$ and retaining the leading radial excursion in Eq.~\eqref{eq:Itheta_drift} gives
\begin{equation}
 \Jt'\simeq
 4b^2\rho_0^3\delta\rho'
 \left\{
 1-\frac{\sin^2i}{2}
 \left[1+\cos(2\omega_\theta\sigma)\right]
 \right\}.
 \label{eq:Itheta_resonant_drift}
\end{equation}

For weakly coupled, nearly separable motion, a leading Fourier description contains harmonics of both fundamental frequencies. Schematically,
\begin{align}
 \delta\rho'
 &=\sum_{n\geq1}A_n
 \sin(n\omega_r\sigma+\alpha_n),\notag\\
 \sin^2\theta
 &=C_0+\sum_{m\geq1}B_m
 \cos(2m\omega_\theta\sigma+\gamma_m).
 \label{eq:resonance_harmonics}
\end{align}
The products in Eq.~\eqref{eq:resonance_harmonics} contain the difference frequencies $n\omega_r-2m\omega_\theta$. Nonlinear mixing can also generate combination harmonics that are not written explicitly. Away from a commensurability, these terms change sign rapidly and largely cancel after integration. The cancellation becomes weaker when
\begin{equation}
 n\omega_r\simeq2m\omega_\theta,
 \qquad n,m\in\mathbb{Z}_{>0}.
 \label{eq:nonlinear_resonance_condition}
\end{equation}
because the difference frequency is then small and the corresponding term can accumulate over many cycles. For example, $n=3$ and $m=1$ give $\omega_\theta/\omega_r\simeq3/2$. Different resonances have different strengths, and high harmonics can be weak for a nearly linear orbit.

Equation~\eqref{eq:nonlinear_resonance_condition} gives candidate commensurabilities, but it is not a sufficient condition for chaos. A stable resonance produces regular phase locking and appears in a return map as an island chain around a stable periodic orbit. Chaos can develop near a separatrix when its stable and unstable branches split and intersect. The overlap of neighboring resonances can make the stochastic layers wider~\cite{Zelenka2020}. This behavior depends on the full orbit and the resonance widths, which cannot be obtained from Eq.~\eqref{eq:nonlinear_resonance_condition} alone. The numerical scan below also lies outside the small-$|b|$ range of the harmonic approximation. We use the resonance argument only to identify a possible coupling mechanism and candidate commensurabilities. It does not predict a universal onset of chaos or identify the resonance responsible for a particular chaotic orbit.

\subsection{Return-map geometry and the sampled quasi-invariant}

We classify the motion with an equatorial Poincar\'e section. Let $\sigma_n$ be successive events satisfying
\begin{equation}
 \theta(\sigma_n)=\frac{\pi}{2},
 \qquad
 \theta'(\sigma_n)>0,
 \label{eq:poincare_section}
\end{equation}
and record
\begin{equation}
 \bm P_n=
 \left[\rho(\sigma_n),\rho'(\sigma_n)\right].
 \label{eq:poincare_map}
\end{equation}
The condition $\theta'>0$ fixes the polar phase and prevents upward and downward crossings from being mixed. The four-dimensional flow is then represented by the two-dimensional return map $\bm P_{n+1}=\mathcal P(\bm P_n)$. A regular quasiperiodic orbit intersects the section on a smooth closed curve. An exactly periodic resonant orbit gives a finite number of points, while nearby regular trajectories form an island chain. A chaotic trajectory is not confined to one curve and spreads through an area of the section. It can also remain near a regular island for a long time before moving into the surrounding stochastic layer. This finite-time behavior is known as stickiness.

We omit the first ten crossings from the displayed sections to reduce the visual influence of the specially chosen initial event. The system is conservative, so these omitted points do not represent relaxation toward a dissipative attractor and do not affect the classification.

At the same crossings we sample
\begin{equation}
 \mathcal I_n=\Jt(\sigma_n).
 \label{eq:section_invariant}
\end{equation}
Sampling at a fixed polar phase removes the fast variation within each cycle. The sequence $\mathcal I_n$ then acts as an approximate label of the return-map curves. For regular motion it is periodic or quasiperiodic and is dominated by a small number of spectral lines. Chaotic transport can instead produce a broadband sequence.

We quantify this difference using the first $N=256$ retained crossings. After subtracting the mean, a Hann window
\begin{equation}
 w_n=\frac12\left[
 1-\cos\left(\frac{2\pi n}{N-1}\right)
 \right]
 \label{eq:hann_window}
\end{equation}
is applied to reduce spectral leakage caused by the finite record:
\begin{equation}
\begin{aligned}
 x_n&=w_n(\mathcal I_n-\overline{\mathcal I}),\\
 \widetilde{x}_k&=\sum_{n=0}^{N-1}
 x_n e^{-2\pi i kn/N}.
\end{aligned}
\label{eq:section_fourier}
\end{equation}
We use the one-sided real transform. The zero-frequency component is omitted, while the Nyquist component is retained, so for the even record length $N=256$ there are $N_f=N/2=128$ retained components. Their power is normalized as
\begin{equation}
\begin{aligned}
 P_k&=\frac{|\widetilde{x}_k|^2}
 {\sum_{j=1}^{N/2}|\widetilde{x}_j|^2},
 \qquad 1\leq k\leq\frac{N}{2},\\
 S_{\mathcal I}&=
 -\frac{\sum_{k=1}^{N/2}P_k\ln P_k}{\ln(N/2)}.
\end{aligned}
\label{eq:spectral_entropy}
\end{equation}
The normalization $\sum_kP_k=1$ gives $0\leq S_{\mathcal I}\leq1$. The entropy is small when the power is concentrated in a few lines and approaches unity when the power is distributed over many modes. This is a spectrum with respect to the crossing number $n$, not a continuous-time frequency spectrum. Its value depends on the record length and windowing, and a regular signal can contain many harmonics. We therefore use $S_{\mathcal I}$ as a diagnostic of the sequence $\mathcal I_n$, not as an independent proof of chaos.

\subsection{Independent sensitivity test}

As an independent test, we calculate the largest finite-time Lyapunov exponent. We use the Euclidean norm of the dimensionless meridional state,
\begin{equation}
 \|\delta\bm X\|_2=
 \sqrt{\delta\rho^2+\delta\rho'^2+
 \delta\theta^2+\delta\theta'^2}.
 \label{eq:state_norm}
\end{equation}
If two infinitesimally close states separate as
\begin{equation}
 \|\delta\bm X(\sigma)\|
 \sim\|\delta\bm X(0)\|e^{\lambda\sigma},
 \label{eq:lyapunov_growth}
\end{equation}
then a positive $\lambda$ indicates exponential sensitivity. We evolve the tangent dynamics rather than subtracting two independently integrated orbits. Writing $\bm X'=\bm F(\bm X)$, the perturbation satisfies
\begin{equation}
 \delta\bm X'=
 \frac{\partial\bm F}{\partial\bm X}\delta\bm X.
 \label{eq:variational_equations}
\end{equation}
The initial tangent direction is proportional to $(1,0.37,0.53,-0.29)$. It is orthogonally projected onto the conserved-energy surface, $\nabla_{\bm X}E^2\mathbin{\cdot}\delta\bm X=0$, and normalized with Eq.~\eqref{eq:state_norm}. The tangent vector is integrated with the orbit, projected again to remove numerical drift normal to the energy surface, and rescaled every $\Delta\sigma=20$; every logarithmic stretching factor is retained:
\begin{equation}
 \lambda(\sigma_{\max})=\frac{1}{\sigma_{\max}}\sum_j
 \ln\frac{\|\delta\bm X_j^{-}\|}
 {\|\delta\bm X_{j-1}^{+}\|}.
 \label{eq:finite_lyapunov}
\end{equation}
Here $-$ and $+$ denote the tangent vector immediately before and after a normalization. These integrations use DOP853 with relative tolerance $2\times10^{-9}$, absolute tolerance $2\times10^{-11}$, and maximum step $0.75$; the tightened run specified below uses $2\times10^{-11}$, $2\times10^{-13}$, and $0.30$. Poincar\'e events are located as roots of $\theta-\pi/2$ with the DOP853 dense interpolant and a bracketing root solver, retaining only the positive-direction crossings. For regular motion, neighboring trajectories can separate linearly or by another power of time, but the resulting $\lambda(\sigma_{\max})$ decreases toward zero, typically as a quantity of order $\ln(\sigma_{\max})/\sigma_{\max}$. For chaotic motion, it approaches a positive value. A positive estimate at one finite time is therefore insufficient; its scaling with longer integrations must also be checked. All members of the scan use the same dimensionless proper time and phase-space norm, so their finite-time values can be compared consistently.

\begin{figure*}[t]
\includegraphics[width=\textwidth]{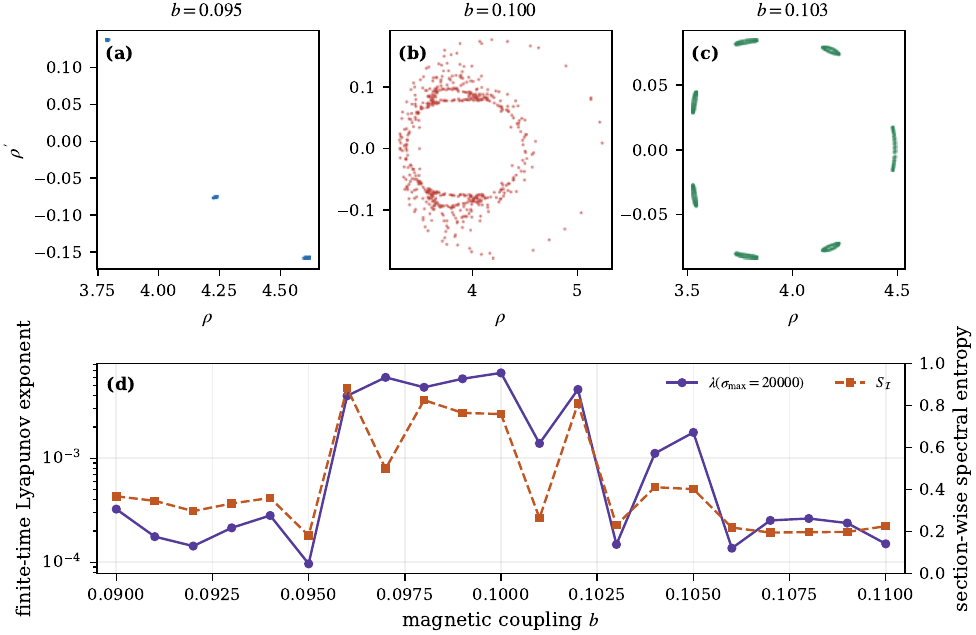}
\caption{Regular and chaotic behavior in the exact orbit family for $\rho_0=5$ and $i=\pi/6$. Panels (a)--(c) show $(\rho,\rho')$ whenever the orbit crosses the equatorial plane with $\theta'>0$, after ten omitted initial crossings. The compact island chains at $b=0.095$ and $b=0.103$ are regular resonant structures; the area-filling points at $b=0.100$ form a stochastic layer. Panel (d) compares the largest finite-time Lyapunov exponent at $\sigma_{\max}=20000$ with the normalized spectral entropy of $\Jt$ sampled at $256$ crossings. Their correlated increase identifies chaotic windows and broadband quasi-invariant behavior, but neither $b$ nor the raw range of $\Jt$ defines a monotonic chaos threshold.}
\label{fig:chaos}
\end{figure*}

\subsection{Numerical classification and limits of the result}

Figure~\ref{fig:chaos} follows the exact initial-data family at $\rho_0=5$ and $i=\pi/6$ through $0.09\leq b\leq0.11$ in steps of $0.001$. This range is outside the small-$|b|$ domain of the perturbative oscillation formulae, but the initial-data construction and the equations integrated are exact within the test-field model. At $b=0.095$ and $b=0.103$, the compact island chains show regular resonant motion. At $b=0.100$, the points spread through a stochastic layer. The corresponding diagnostics are
\begin{equation}
\begin{array}{c|ccc}
b & 0.095 & 0.100 & 0.103\\ \hline
S_{\mathcal I} & 0.180 & 0.759 & 0.230\\
\lambda(20000) & 9.67\times10^{-5}
& 6.61\times10^{-3} & 1.48\times10^{-4}.
\end{array}
\label{eq:chaos_representatives}
\end{equation}
When $\sigma_{\max}$ is doubled to $40000$, the estimates at $b=0.095$ and $b=0.103$ decrease to $1.61\times10^{-5}$ and $8.74\times10^{-5}$, respectively. The estimate at $b=0.100$ remains positive at $6.12\times10^{-3}$. This corresponds to a Lyapunov time of about $164$ in units of $\sigma$. The return maps and the integration-time dependence of $\lambda(\sigma_{\max})$ give the same classification.

The behavior is not monotonic in $b$. The low estimate at $b=0.095$ is followed by positive estimates at several neighboring points, while the estimate at $b=0.103$ again decreases with integration time. The grid therefore does not define a critical coupling. It follows one path through initial-data space with $\Delta b=0.001$. A finer grid, or another choice of $\rho_0$, $i$, $E$, or $\ell$, may give a different sequence of regular and chaotic windows. We leave the intermediate finite-time values unclassified.

The raw variation of the quasi-invariant does not distinguish these orbits. The fractional ranges of $\Jt$ are $0.508$, $0.526$, and $0.483$ for the three cases, although only the middle orbit has a persistent positive Lyapunov exponent. The difference is in the fixed-phase sequence: $\mathcal I_n$ becomes broadband when the regular section curves are replaced by a stochastic layer.

We repeated the $b=0.100$ calculation after tightening the relative and absolute tolerances from $2\times10^{-9}$ and $2\times10^{-11}$ to $2\times10^{-11}$ and $2\times10^{-13}$. This gives $\lambda(20000)=7.71\times10^{-3}$ and reduces the maximum relative normalization error from $4.95\times10^{-12}$ to $6.83\times10^{-15}$. We do not expect pointwise convergence of a chaotic trajectory after its shadowing time. Changing the tolerances then produces a different path through the same stochastic layer. The robust results are the persistent positive Lyapunov scale, the return-map geometry, and their contrast with the neighboring regular cases, rather than agreement in the last reported digits.

We do not assign a particular integer pair $(n,m)$ in Eq.~\eqref{eq:nonlinear_resonance_condition} to the $b=0.100$ stochastic layer because we did not calculate a frequency map across this strong-coupling scan. The exact drift identifies radial--polar coupling, and its perturbative form gives candidate commensurabilities. The independently identified chaotic windows are accompanied by broadband behavior of the sampled quasi-invariant. Neither the drift nor the spectral entropy alone is a condition for chaos.

\section{Perturbative oscillation formulae}\label{sec:oscillations}

We now derive approximate formulae for the polar oscillation and radial breathing in the weak-field, near-circular regime.

We first freeze the radius at $\rho=\rho_0$ and use the turning-point value of $\Jt$. Define
\begin{equation}
 \mathcal D=\frac{\ell^2}{b^2\rho_0^4\cos^2 i},
 \qquad
 \eta=\frac{\sin^2 i}{\mathcal D-\cos^2 i} .
 \label{eq:elliptic_parameters}
\end{equation}
At $b=0$, $\mathcal D$ is singular. The geodesic formulae must therefore be obtained from the smooth $b\to0$ limit rather than by direct substitution in Eq.~\eqref{eq:elliptic_parameters}. For nonzero coupling, the frozen-radius polar motion is
\begin{equation}
 \cos\theta(\sigma)
 \simeq
 \sin i\,\mathrm{cn}\!\left(\Omega_\theta\sigma\mid\eta\right),
 \qquad
 \Omega_\theta=|b|\sqrt{\mathcal D-\cos^2 i},
 \label{eq:theta_cn}
\end{equation}
where $\mathrm{cn}$ is a Jacobi elliptic function and $\eta$ is its elliptic parameter. The parameter $\eta$ measures the anharmonicity of the polar motion. Thus, $\eta\ll1$ means that the motion is nearly sinusoidal; it does not require a small inclination. For the representative orbit, $\eta=4.50\times10^{-3}$. Since $\mathrm{cn}(u\mid\eta)$ has period $4K(\eta)$, the polar angular frequency is
\begin{equation}
 \omega_\theta=
 \frac{\pi\Omega_\theta}{2K(\eta)},
 \label{eq:omega_theta}
\end{equation}
where $K$ is the complete elliptic integral of the first kind. When $\eta\ll1$,
\begin{equation}
 \cos\theta(\sigma)\simeq\sin i\cos(\Omega_\theta\sigma),
 \qquad
 \Omega_\theta\simeq\frac{\ell}{\rho_0^2\cos i} .
\end{equation}

Write
\begin{equation}
 \rho(\sigma)=\rho_0+\delta\rho(\sigma),
 \qquad |\delta\rho|\ll\rho_0 .
\end{equation}
The frozen-radius invariant and Eq.~\eqref{eq:theta_cn} imply
\begin{equation}
\theta'^2+\frac{\ell^2}{\rho_0^4\sin^2\theta}
=\frac{\ell^2}{\rho_0^4\cos^2 i}
-b^2\sin^2 i\,
\mathrm{sn}^2(\Omega_\theta\sigma\mid\eta).
\label{eq:polar_force_identity}
\end{equation}
Linearizing the exact radial force about the simultaneous radial and polar turning point and retaining this leading polar forcing gives
\begin{equation}
 \delta\rho''+\kappa^2\delta\rho
 \simeq
 -2b^2(\rho_0-1)\sin^2 i\,
 \mathrm{sn}^2(\Omega_\theta\sigma\mid\eta),
 \label{eq:radial_driven}
\end{equation}
where
\begin{equation}
 \kappa^2=
 \frac{3\ell^2(\rho_0-2)}{\rho_0^5\cos^2 i}
 -\frac{1-2b\ell}{\rho_0^3}
 +b^2\cos^2 i .
 \label{eq:kappa_def}
\end{equation}
The initial conditions give $\delta\rho(0)=\delta\rho'(0)=\delta\rho''(0)=0$. The quantity $\kappa^2$ is minus the radial derivative of the exact radial force at the initial simultaneous turning point, with $\theta$ and $\theta'$ fixed at their initial values. Equation~\eqref{eq:radial_driven} retains the leading polar forcing, of order $b^2\sin^2 i$, and neglects terms of order $b^2\delta\rho/\rho_0$ and higher.

The radial restoring coefficient may be evaluated at the initial polar turning point, as in Eq.~\eqref{eq:kappa_def}, or averaged over one polar cycle. This choice does not affect Eq.~\eqref{eq:radial_driven} at the retained order. To see this, write
\begin{equation}
 \kappa^2=K_0+bK_1+b^2K_2+\mathcal O(b^3).
\end{equation}
The two prescriptions have the same coefficients $K_0$ and $K_1$ but can differ in $K_2$. Hence, $\Delta\kappa^2=O(b^2)$. Since the forcing in Eq.~\eqref{eq:radial_driven} gives $\delta\rho=O(b^2)$, the change in the radial equation is only $\Delta\kappa^2\delta\rho=O(b^4)$. This is beyond the second-order accuracy used here. The approximation also requires $\kappa^2>0$, $\eta\ll1$, $\Delta\rho_{\rm est}/\rho_0\ll1$, and sufficient separation from the driven resonance discussed below.

For $\eta\ll1$, define
\begin{equation}
 A=b^2(\rho_0-1)\sin^2 i .
\end{equation}
The driven solution becomes
\begin{equation}
\begin{aligned}
 \delta\rho(\sigma)\simeq{}&
 \frac{A}{\kappa^2}
 \left[\cos(\kappa\sigma)-1\right]\\
 &+\frac{A}{\kappa^2-4\Omega_\theta^2}
 \left[\cos(2\Omega_\theta\sigma)-\cos(\kappa\sigma)\right].
\end{aligned}
\label{eq:delta_rho_solution}
\end{equation}
Equation~\eqref{eq:delta_rho_solution} has three parts: a static radial displacement, a free oscillation at $\kappa$, and a driven response at $2\Omega_\theta$. The forcing frequency is doubled because the radial equation depends on the square of the polar oscillation and repeats twice in one polar cycle. The solution applies away from the resonance $\kappa=2\Omega_\theta$. Near this condition, the denominator $\kappa^2-4\Omega_\theta^2$ becomes small and a separate resonant analysis is required.

A conservative amplitude estimate is
\begin{equation}
 \Delta\rho_{\rm est}=
 2\left|\frac{A}{\kappa^2}\right|
 +2\left|\frac{A}{\kappa^2-4\Omega_\theta^2}\right| .
 \label{eq:delta_rho_est}
\end{equation}
The practical small-excursion condition is
\begin{equation}
 \frac{\Delta\rho_{\rm est}}{\rho_0}\ll1.
 \label{eq:small_excursion}
\end{equation}
A net cycle-to-cycle drift metric over one polar period $T_\theta=2\pi/\omega_\theta$ is
\begin{equation}
 \epsilon_{\rm qi}^{\rm cyc}
 \equiv
 \frac{1}{\mathcal I_{\theta,0}}
 \left|
 \int_{\sigma}^{\sigma+T_\theta}
 \mathcal I_\theta'\,d\sigma
 \right|\ll1 .
 \label{eq:cycle_drift}
\end{equation}
Using the exact drift law~\eqref{eq:Itheta_drift}, $\rho\simeq\rho_0$, $\sin^2\theta\leq1$, and the conservative velocity estimate $|\rho'|\lesssim\kappa\Delta\rho_{\rm est}$ gives
\begin{equation}
 \epsilon_{\rm qi}^{\rm cyc}
 \lesssim
 \frac{8\pi b^2\rho_0^3\kappa\Delta\rho_{\rm est}}
 {\mathcal I_{\theta,0}\omega_\theta}
 \equiv\epsilon_{\rm qi}.
 \label{eq:quasi_condition}
\end{equation}
This is an upper estimate because the instantaneous radial speed is replaced by its characteristic maximum over the full cycle. In the exact orbit, sign changes of $\rho'$ produce cancellations and reduce the measured net drift. Away from the driven resonance, $\Delta\rho_{\rm est}=O(b^2)$, so Eq.~\eqref{eq:quasi_condition} agrees with the $O(b^4)$ hierarchy stated after Eq.~\eqref{eq:Itheta_drift}.

\begin{figure}[t]
\includegraphics[width=\columnwidth]{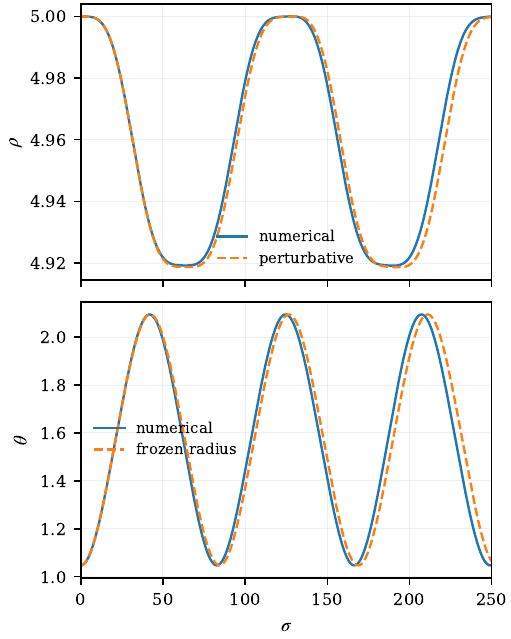}
\caption{Numerical and perturbative radial and polar oscillations for $b=0.01$, $i=\pi/6$, and $\rho_0=5$.}
\label{fig:analytic_compare}
\end{figure}

For the representative orbit, the perturbative values are
\begin{equation}
 \omega_\theta=0.07442,
 \qquad
 \kappa=0.04960 .
\end{equation}
Figure~\ref{fig:analytic_compare} compares the perturbative formulae with the full integration. The agreement is good over several cycles; the remaining phase difference is expected because the polar solution was derived at fixed radius.

\subsection{Direct numerical frequency validation}

We test the perturbative frequencies by measuring the intervals between successive lower polar turning points and successive radial maxima. These events are the positive-direction roots of $\theta'=0$ and the negative-direction roots of $\rho'=0$, respectively. We locate them with the DOP853 dense interpolant and a bracketing root solver. If $\sigma_k^{(\theta)}$ and $\sigma_k^{(r)}$ denote the events, we define
\begin{equation}
 \omega_\theta^{\rm num}=\frac{2\pi}{\langle\sigma_{k+1}^{(\theta)}-\sigma_k^{(\theta)}\rangle},
 \qquad
 \omega_r^{\rm num}=\frac{2\pi}{\langle\sigma_{k+1}^{(r)}-\sigma_k^{(r)}\rangle}.
 \label{eq:numerical_frequencies}
\end{equation}
For the representative orbit, the measured values agree with the perturbative predictions at the $1$--$2\%$ level, while their ratio agrees to better than $0.2\%$:
\begin{equation}
\begin{array}{c|ccc}
 & \text{perturbative} & \text{numerical} & \text{difference}\\ \hline
\omega_\theta & 0.07442 & 0.07564 & 1.64\%\\
\omega_r & 0.04960 & 0.05031 & 1.44\%\\
\omega_\theta/\omega_r & 1.500 & 1.503 & 0.20\%
\end{array}
\label{eq:frequency_comparison}
\end{equation}

\begin{figure*}[t]
\includegraphics[width=\textwidth]{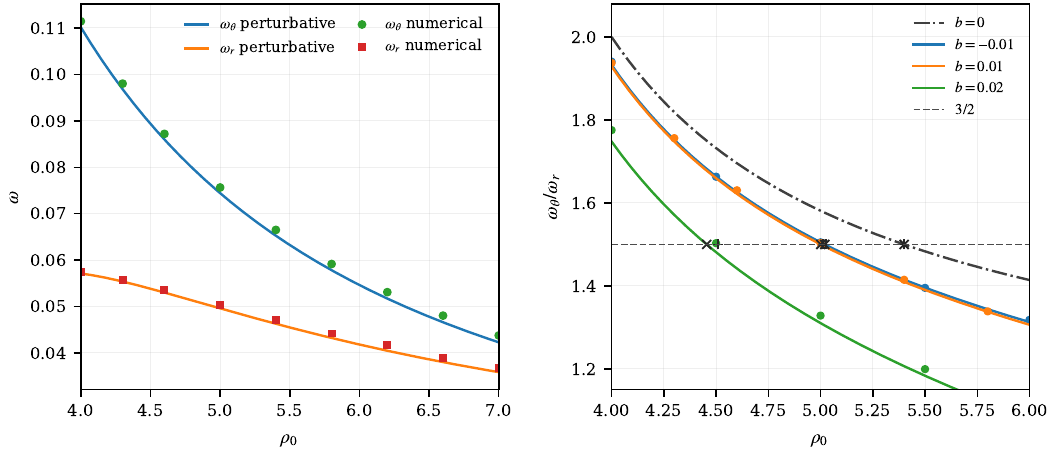}
\caption{Direct numerical validation for $i=\pi/6$. Left: polar and radial frequencies for $b=0.01$. Curves show Eqs.~\eqref{eq:omega_theta} and \eqref{eq:kappa_def}, while markers are extracted from the full numerical trajectories over $300\leq\sigma\leq3000$. Right: polar-to-radial frequency ratio for the geodesic limit and three signed magnetic couplings. Solid curves are perturbative and circular markers are numerical. The dashed line marks $3/2$; crosses and plus signs on it show the perturbative and numerical roots listed in Table~\ref{tab:crossings}.}
\label{fig:frequency_validation}
\end{figure*}

Figure~\ref{fig:frequency_validation} extends this test over a sequence of guiding radii. The left panel shows the results for $b=0.01$. The right panel includes the geodesic case $b=0$, both orientations $b=\pm0.01$, and the stronger weak-coupling case $b=0.02$. The magnetic interaction shifts the radius at which the ratio is $3:2$. Tightening the relative and absolute tolerances to $2\times10^{-12}$ and $2\times10^{-14}$ changes each of $\omega_\theta$, $\omega_r$, and $\vL$ by less than $2\times10^{-12}$ fractionally for the representative orbit. We restrict the comparison to trajectories that remain near-circular.

Table~\ref{tab:crossings} gives the displacement for $i=\pi/6$. The perturbative roots use Eqs.~\eqref{eq:omega_theta} and \eqref{eq:kappa_def}. The numerical roots use the event-extracted full-orbit frequencies. At $b=0$, we use the exact geodesic epicyclic result because the force-balanced initial data have no radial breathing to time directly. The two methods give the same direction and scale of the shift. Their difference increases at $b=0.02$, where the radial excursion is larger and the perturbative expansion is less accurate.

\begin{table}[t]
\caption{Guiding radius of the polar--radial $3:2$ crossing for $i=\pi/6$.}
\label{tab:crossings}
\begin{ruledtabular}
\begin{tabular}{ccc}
$b$ & Perturbative $\rho_{3:2}$ & Numerical $\rho_{3:2}$ \\
\hline
$0$ & $5.4000$ & $5.4000$ \\
$-0.01$ & $5.0201$ & $5.0280$ \\
$0.01$ & $5.0013$ & $5.0101$ \\
$0.02$ & $4.4552$ & $4.5088$ \\
\end{tabular}
\end{ruledtabular}
\end{table}

\section{Relativistic Larmor precession}\label{sec:precession}

The transformation
\begin{equation}
 \bar\phi=\phi+\vL\sigma
 \label{eq:rotating_transform_repeat}
\end{equation}
defines a signed Larmor rate $\vL$: the orbital plane has nodal precession rate $-\vL$ relative to the asymptotic azimuthal coordinate. Equation~\eqref{eq:phidot} shows immediately that
\begin{equation}
 \vL\simeq b
\end{equation}
at first order in the magnetic coupling. This leading term is the familiar Larmor precession; the result sought here is its relativistic correction at nonzero inclination.

A more accurate expression follows from the frozen-radius polar solution. Using the parameters in Eq.~\eqref{eq:elliptic_parameters}, define
\begin{equation}
 \nu=-\tan^2 i .
\end{equation}
Let $\Pi(\nu,\eta)$ be the complete elliptic integral of the third kind. Over one polar period $T_\theta$, the unwrapped shifted azimuth must return to the same physical direction after one revolution in the co-precessing frame:
\begin{equation}
 \Delta\bar\phi=\Delta\phi+\vL T_\theta=2\pi.
 \label{eq:closure_condition}
\end{equation}
Thus, $\vL=2\pi/T_\theta-\langle\phi'\rangle=\omega_\theta-\langle\phi'\rangle$. Evaluating the cycle average with the frozen-radius solution gives
\begin{equation}
 \vL=
 b+\frac{\pi |b|\sqrt{\mathcal D-\cos^2 i}}{2K(\eta)}
 -\frac{\ell}{\rho_0^2\cos^2 i}
 \frac{\Pi(\nu,\eta)}{K(\eta)} .
 \label{eq:vp_exact}
\end{equation}
This expression is exact for the auxiliary frozen-radius problem. Its weak-field expansion is
\begin{equation}
 \vL\simeq b-\frac{1}{2}b^2\rho_0\cos i\sqrt{2\rho_0-3} .
 \label{eq:vp_approx}
\end{equation}
For the representative orbit, Eqs.~\eqref{eq:vp_exact} and \eqref{eq:vp_approx} give
\begin{equation}
 \vL=0.009420,
 \qquad
 \vL=0.009427,
\end{equation}
respectively. Direct phase extraction from successive polar cycles gives
\begin{equation}
 \vL^{\rm num}=0.009431,
\end{equation}
with a cycle-to-cycle standard deviation $2.3\times10^{-6}$. The second-order expression is therefore closer to the full breathing orbit than the frozen-radius value.

\begin{table}[t]
\caption{Signed Larmor rate for $b=0.01$, $i=\pi/6$, and $\rho_0=5$.}
\label{tab:vp}
\begin{ruledtabular}
\begin{tabular}{lc}
Estimate & $\vL$ \\
\hline
First order & $0.0100$ \\
Frozen-radius elliptic expression & $0.009420$ \\
Second-order expression & $0.009427$ \\
Numerical phase extraction & $0.009431$ \\
\end{tabular}
\end{ruledtabular}
\end{table}

To restore physical units, use
\begin{equation}
 r_g=\frac{2GM}{c^2},
 \qquad
 \sigma=\frac{c\tau}{r_g},
\end{equation}
where $c$ is the speed of light. The proper-time precession period is therefore
\begin{equation}
 T_p^{(\tau)}
 =\frac{2\pi r_g}{c|\vL|}
 =\frac{4\pi GM}{c^3|\vL|}
 \simeq
 \frac{61.9}{|\vL|}\left(\frac{M}{M_\odot}\right)\,\mu{\rm s} .
 \label{eq:Tp_tau}
\end{equation}
Using Eq.~\eqref{eq:vp_approx},
\begin{equation}
 T_p^{(\tau)}
 \simeq
 \frac{4\pi GM}{c^3}
 \left|b-\frac{1}{2}b^2\rho_0\cos i\sqrt{2\rho_0-3}\right|^{-1} .
 \label{eq:Tp_weak}
\end{equation}
For the representative orbit,
\begin{equation}
 T_p^{(\tau)}\simeq 6.57\left(\frac{M}{M_\odot}\right){\rm ms} .
\end{equation}
A coordinate-time estimate follows by multiplying by the near-circular redshift factor $E/(1-1/\rho_0)$. For the representative orbit this factor is $1.178$, giving
\begin{equation}
 T_p^{(t)}\simeq 7.74\left(\frac{M}{M_\odot}\right){\rm ms}.
\end{equation}
Thus the corresponding distant-observer period is approximately $77.4\ {\rm ms}$ for a $10M_\odot$ black hole, $9.2$ hours for Sgr~A* if $M=4.3\times10^6M_\odot$, and $1.6$ years for M87* if $M=6.5\times10^9M_\odot$.

The roughly $11$-year variation of the M87 jet position angle reported in Ref.~\cite{Cui2023} is much longer than the representative $b=0.01$ single-particle estimate. This is not a fit. A smaller $|b|$ (approximately $1.5\times10^{-3}$ at otherwise fixed representative parameters), a different guiding radius, or collective disk dynamics can lengthen the period. The comparison only places the mass scaling on an observational timescale.

For comparison, the tilted-Kerr calculation of Ref.~\cite{AlZahrani2024} found characteristic distant-observer periods of a few seconds for stellar-mass black holes and from a few days to a few years for supermassive black holes. Those are single-orbit Lense--Thirring estimates whose value depends on the spin and orbital radius; the present Larmor period instead depends on the signed particle--field coupling $b$. The two mechanisms have the same linear scaling with black-hole mass but need not have the same numerical period.

In relativistic thin-disk models, the dominant motion outside the plunging region is approximately circular, with a slower inward drift~\cite{AbramowiczFragile2013}. The particle precession period obtained here may therefore provide a local dynamical timescale for a tilted magnetized flow. A fluid disk, however, has pressure, viscosity, magnetic stresses, and differential precession, so its global precession frequency cannot be obtained by identifying it with a single-particle value.

\begin{figure}[t]
\includegraphics[width=\columnwidth]{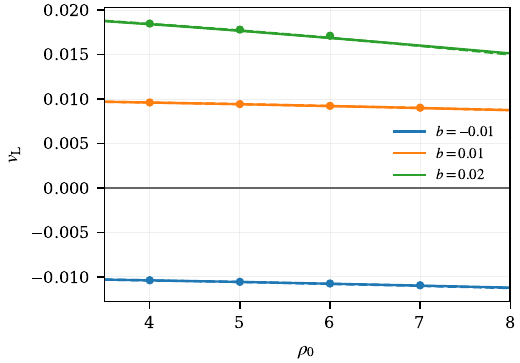}
\caption{Signed relativistic Larmor rate as a function of the guiding radius for $i=\pi/6$. Solid curves show the frozen-radius elliptic expression, dashed curves show the second-order approximation, and circles show numerical phase extraction from the breathing trajectories. Positive and negative $b$ reverse the direction of nodal precession.}
\label{fig:vp}
\end{figure}

\section{Polar-radial frequency ratio and possible QPO relevance}\label{sec:qpo}

The tilted near-circular orbit has a polar frequency and a radial-breathing frequency. Ratios of $3:2$ and epicyclic resonances are widely discussed in black-hole binaries~\cite{RemillardMcClintock2006,KluzniakAbramowicz2002,Strohmayer2001,AbramowiczKluzniak2001}, and charged-particle oscillations in uniform magnetic fields have also been applied to this problem~\cite{Kolos2015,Tursunov2016,Kolos2017,Qi2023}. We do not construct a complete high-frequency-QPO model here.

The perturbative ratio is
\begin{equation}
 \mathcal R(\rho_0,i,b)
 =\frac{\omega_\theta}{\omega_r}
 \simeq
 \frac{\omega_\theta}{\kappa},
 \label{eq:ratio_def}
\end{equation}
so that a $3:2$ polar--radial resonance satisfies
\begin{equation}
 \frac{\omega_\theta}{\kappa}=\frac{3}{2} .
 \label{eq:32_condition}
\end{equation}
In the geodesic limit,
\begin{equation}
 \mathcal R(\rho_0,i,0)
 =\sqrt{\frac{\rho_0}{\rho_0-3}},
 \label{eq:ratio_geodesic}
\end{equation}
which is independent of inclination and already equals $3/2$ at $\rho_0=27/5$. The magnetic interaction therefore shifts an existing Schwarzschild crossing; it does not create the $3:2$ ratio.

For the representative orbit, perturbation theory gives $1.500$, while direct extraction from the full trajectory gives
\begin{equation}
 \frac{\omega_\theta^{\rm num}}{\omega_r^{\rm num}}=1.503 .
\end{equation}
The agreement shows that the magnetic displacement is not an artifact of the frozen-radius approximation. Figure~\ref{fig:frequency_validation} also shows that the numerical and perturbative ratios follow one another over a sequence of guiding radii.

To convert the dimensionless proper-time angular frequencies to approximate Schwarzschild coordinate-time frequencies, we use
\begin{equation}
 \nu_j\simeq
 \frac{c^3}{4\pi GM}
 \frac{1-1/\rho_0}{E}
 \omega_j .
 \label{eq:frequency_conversion}
\end{equation}
Using the directly measured frequencies gives
\begin{equation}
\begin{aligned}
 \nu_\theta&\simeq
 1.04\times10^3\left(\frac{M_\odot}{M}\right){\rm Hz},\\
 \nu_r&\simeq
 6.90\times10^2\left(\frac{M_\odot}{M}\right){\rm Hz}.
\end{aligned}
\end{equation}
For a $10M_\odot$ black hole these are approximately $104$ Hz and $69$ Hz.

These mass-scaled values hold at fixed dimensionless coupling $b$; maintaining the same $b$ while changing $M$ requires the product of field strength and particle charge-to-mass ratio to scale as $M^{-1}$. They are therefore illustrative timescales, not parameter-free predictions.

These frequencies belong to one charged-particle trajectory. An observable QPO requires coherent motion of a sufficiently large emitting region and a corresponding change in flux, spectrum, or polarization. Our result identifies possible dynamical frequencies but does not explain how a real accretion flow excites them or converts them into radiation. That problem requires pressure, magnetic stresses, collective motion, and radiative transfer.

\section{Summary}\label{sec:summary}

We studied inclined near-circular orbits of charged particles around a Schwarzschild black hole immersed in a weak, asymptotically uniform magnetic field. The initial point was chosen to be both a lower polar turning point and a radial turning point. Instantaneous radial force balance then gave the canonical azimuthal angular momentum in Eq.~\eqref{eq:Lpm}, while the four-velocity normalization condition gave the conserved energy in Eq.~\eqref{eq:E2_tilt}.

We showed that, for every nonzero magnetic coupling, no non-equatorial timelike constant-radius orbit exists. The inclined trajectories must therefore undergo radial breathing. The geodesic limit is excluded from this no-go statement and retains the familiar tilted circular orbits. A polar quasi-invariant $\Jt$ was introduced to describe the polar motion. Its exact drift is proportional to the radial velocity. In the weak-coupling tests with $b=\pm0.01$, including inclinations through $\pi/4$, its fractional variation remains below $1.92\times10^{-3}$ through $\sigma=20000$. The stronger stress tests reach larger but still bounded variations, up to $4.47\times10^{-2}$ at $b=0.03$.

We also clarified the scope of the quasi-invariant. Its nonconservation is not a general measure of nonintegrability: even regular helical motion in the flat-space uniform-field limit can have a changing restored quantity $\widehat{\mathcal I}_\theta$ when described in spherical coordinates. The exact drift identifies radial--polar coupling, while its perturbative harmonic content identifies frequency commensurabilities at which that coupling can accumulate coherently. These commensurabilities indicate susceptibility to resonance, not a sufficient condition or universal threshold for chaos.

Beyond the perturbative domain, the exact orbit family shows interleaved regular and chaotic windows. The raw variation of $\Jt$ is not a chaos criterion because neighboring regular resonant orbits have similarly large excursions. We classify the motion using equatorial Poincar\'e sections and the integration-time scaling of the largest finite-time Lyapunov exponent, with tangent vectors projected onto the conserved-energy surface. When sampled at the same polar phase, $\Jt$ gives a low-entropy, line-dominated sequence for regular island-chain orbits and a broadband sequence in the stochastic layer. The grid with $\Delta b=0.001$ shows nonmonotonic windows rather than a critical coupling. We leave the intermediate finite-time values unclassified and do not assign a specific resonance order to the chaotic layer. Thus, the sampled quasi-invariant supports the independent chaos diagnostics but does not provide an analytic theory for the onset of chaos.

We derived a Jacobi-elliptic approximation for the polar motion and a driven-oscillator approximation for the radial motion. The numerical and perturbative frequencies agree at the percent level. Comparisons over several guiding radii, both magnetic orientations, and the geodesic baseline show how the magnetic interaction displaces the familiar Schwarzschild $3:2$ crossing in the region where the motion remains near-circular.

The orbit also undergoes Larmor precession. The leading rate is $\vL=b$; the frozen-radius elliptic result, its relativistic second-order correction, and numerical phase extraction agree closely. Within the kinematics of a relativistic thin disk, this precession provides a possible local timescale for the wobbling of a tilted flow. A complete disk model would require the collective dynamics of the magnetized plasma.

\end{document}